\documentclass[aps,prd,10pt,onecolumn,notitlepage,nofootinbib,superscriptaddress]{revtex4-2}
\usepackage[T1]{fontenc}
\usepackage[utf8]{inputenc}
\usepackage{lmodern,amsmath,amssymb,bm,booktabs,graphicx}
\usepackage{xcolor}
\usepackage[colorlinks=true,linkcolor=blue,citecolor=blue,urlcolor=blue]{hyperref}
\newcommand{\dd}{\mathrm d}
\newcommand{\Tr}{\operatorname{Tr}}
\newcommand{\B}{\mathcal B}
\newcommand{\HH}{\mathcal H}
\newcommand{\Mpl}{M_{\mathrm{Pl}}}
\newcommand{\ren}{\mathrm{ren}}
\newcommand{\ct}{\mathrm{ct}}

\newcommand{\id}{\mathbf 1}
\newcommand{\new}[1]{{ #1}}
\begin{document}
\title{Scalar in de Sitter and quadratic $\mathcal{R} ^2 $ gravity: Dyson-Schwinger Approach}
\author{Marco Frasca}
\affiliation{Independent Researcher, Rome, Italy}
\author{Anish Ghoshal}
\affiliation{Department of Physics and Astronomy, University of Sussex, Brighton BN1 9RH, United Kingdom}
\date{\today}
\begin{abstract}
Heavy fields during inflation imprint oscillatory, Boltzmann-suppressed signals on primordial non-Gaussianity, with frequency and amplitude fixed by their mass. For an interacting field this mass is the propagator pole, not the curvature of the effective potential. We compute the one-loop resonance of a tilted quartic scalar on
four-dimensional de Sitter spacetime from a strict $\hbar$ expansion of the
Dyson-Schwinger hierarchy. The nonzero field expectation value $\langle\phi\rangle$ induces a cubic
coupling $g_3=6\lambda\langle\phi\rangle$, with $\lambda$ the quartic
self-coupling, whose nonlocal self-energy splits the resonance pole from the
curvature of the effective potential. Fixing the field normalization by a Euclidean
response condition, we arrive at a spectral representation
in which three universal functions of the principal-series mass determine
the pole-curvature splitting, the residue, and the width. We evaluate
them with full curvature dependence and derive their flat-space limits and
leading analytic curvature corrections. The width is suppressed as $e^{-\pi m/H}$ at large mass, whereas the
splitting between the pole mass $m_{\rm pole}$ and the static-response mass
$M_C$, defined by the inverse response to a uniform source, tends to the
finite flat-space value
$m_{\rm pole}^2-M_C^2=-\hbar g_3^2(11/6-\pi/\sqrt3)/(32\pi^2)$, so a narrow
resonance need not have its pole at $M_C$, with H being the scale of Hubble. Therefore a narrow
resonance does not have its pole at the static-response mass. The results hold for any canonical scalar with a local cubic
self-coupling under the same state and mass assumptions. We also study as an illustrative example the case of quadratic $\mathcal{R}+\mathcal{R} ^2$ gravity; identifying it with
the scalaron requires a separate matching calculation. Finally, we perform perturbative comparison between Dyson-Schwinger and Functional Group Renormalization approaches establishing an identity, and set up the two-loop extension.
\end{abstract}
\maketitle

\section{Introduction}

Cosmic inflation probes physics at the Hubble scale (H). During inflation particle content of the Universe, that is partcles with masses m of order $H$ leave characteristic oscillatory imprints on primordial correlators  also known as cosmological collider physics \cite{chenwang,am,lbp,Bhattacharya:2026spa}. For a principal-series scalar the squeezed-limit of primordial non-Gaussianity signal oscillates with frequency $\mu=\sqrt{m^2/H^2-9/4}$.The amplitude of this signal is Boltzmann suppressed $e^{-\pi\mu}$ \cite{am,lbp}. For an interacting massive field that mass is the propagator pole rather than the curvature of the effective potential, and loop corrections corrects the mass but not the curvature \cite{cwx17}. In this paper we develop a method and a framework which determines this separation in de Sitter space with keeping full curvature dependence.

The curvature of any effective potential measures the inverse susceptibility of an interacting field to a uniform external source. The propagator pole on the other hand characterizes a propagating excitation through its mass and, for a resonance-like case, its damping rate. At the tree level, the pole mass squared is equal to the curvature of the potential. Loop corrections distinguishes the two since the static susceptibility probes the self-energy at the zero harmonic, whereas the pole probes its analytic continuation to the resonance regime. On de Sitter spacetime, curvature may lead to opening of decay channels that are kinematically otherwise forbidden in flat space. In the absence of a global momentum-space particle interpretation, the pole of the propagator is a spectral characterization of the resonance.

Bros, Epstein, and Moschella formulated particle decay in de Sitter spacetime in spectral terms \cite{bros}; see also Ref.~\cite{bem08}. A complementary approach on the other hand uses the dynamical renormalization group to describe the relaxation of fields during inflation \cite{boyanovsky}. For a scalar with a cubic self-interaction, it was found that the one-loop decay rate is exponentially suppressed when the mass is large compared with the Hubble scale, see detail in Ref. \cite{jlr}.

In this paper, we work in the Euclidean state, where perturbation theory for massive fields is well defined as we know \cite{marolf}. One-loop corrections to massive de Sitter propagators with cubic and quartic interactions were estimated in Ref.~\cite{mm10}, and residues of poles in analytically continued Euclidean correlators were investigated as a perturbative de Sitter $S$-matrix in Ref. \cite{mms}. Spectral representations of de Sitter correlators make positivity constraints explicit and provide inversion formulas for recovering the spectral density, including its resonance structure, see Ref. \cite{dpgk,hpsv,kl} for detail. Related cosmological bootstrap and spectral methods have been applied to inflationary correlators at tree level and one loop \cite{ablp,xz}. Zhang considered massive scalar bubble diagrams in cosmological correlators using dimensional regularization \cite{zhang}; see also Ref.~\cite{premkumar}. In our calculation, the spectral density of the one-loop bubble determines both the dispersive shift of the resonance and its width. it is important to note that we will have the derivative of the same bubble at the pole fixing the one-loop correction to the residue.

For light scalar fields in de Sitter spacetime, infrared fluctuations can enhance higher-loop contributions leading to a modification of the usual perturbative power counting. Stochastic methods describe the equilibrium distribution of long-wavelength fluctuations \cite{sy}, while Euclidean methods isolate the zero mode of the system \cite{bm}. This method obtains Lorentzian correlators by analytic continuation from the sphere \cite{lopez}. Other treatments include infrared Schwinger–Dyson resummations \cite{gautier}, effective theories for light scalars with quartic self-interactions \cite{gorbenko}, and nonperturbative functional renormalization-group (FRG) flows \cite{gs,gsp}. Large-$N$ resummations can also give the effective potential on de Sitter space \cite{serreau}. Several kinds of loop corrections during inflation have been analysed in Refs.~\cite{weinberg05,sz10,cwx16}. In this paper, we will study a massive scalar in the principal series with a nonzero field expectation value. For the parameters considered here, the strict expansion in \(\hbar\) remains viably applicable.

The difference between the pole mass squared and the curvature of the effective potential is familiar from flat-space field theory. Here we determine the full de Sitter curvature dependence of three one-loop functions. The function \(\mathcal D\) governs the real shift of the pole relative to the potential curvature, \(\mathcal Q\) the correction to the real part of the pole residue, and \(\mathcal W\) the absorptive shift. In the Dyson–Schwinger (DS) expansion, the shift of the mean field and the bubble generated by the cubic interaction both enter at order \(\hbar\). We normalize the static response at the zero harmonic by fixing the slope of the inverse propagator between the zero and first spherical harmonics. With the inputs matched in this manner, the resulting twice-subtracted dispersion relation then removes the freedom to add finite local mass and kinetic terms. Therefore one may express the nonlocal correction in terms of the bubble spectral density.

We evaluate all three functions at one loop, retaining their full dependence on the curvature. We derive their flat-space limits and obtain the leading analytic curvature corrections to \(\mathcal D\) and \(\mathcal Q\). At large mass, the width reproduces the exponential suppression found in Ref.~\cite{jlr} well known, providing an independent check on the absorptive part of the calculation. 

The same three functions describe the equal-mass bubble for any canonically normalized scalar with a local, non-derivative cubic self-interaction terms, provided the expansion is taken about a constant de Sitter-invariant mean in the Euclidean state and also given that the internal mass lies in the principal series. The cubic coupling enters through the common factor \(g_b=g_3^2/(2H^2)\), where \(H\) is the Hubble rate and $g_3$ the coupling of the cubic term in the field fluctuations around its average. With these assumptions, the result gives the cubic scalar-loop contribution in spectator Higgs or curvaton models~\cite{cwx16,cwx17}. Contributions from other species, loops with unequal internal masses, derivative interactions, and gauge or fermion loops require separate kernels, we do not tackle those in this analysis.

As an illustrative example, we investigate \(\mathcal{R}+\mathcal{R}^2\) gravity, reduced to a scalar theory, Ref.~\cite{cfg}, now on a fixed de Sitter background. Its relation to canonical scalaron is obtained by comparing the vacuum conditions and kinetic terms of the two theories. In the past, the authors have obtained the DS hierarchy in differential form \cite{bms} applied to mass gaps in strongly coupled scalar, gauge, Yukawa and in gravitational theories \cite{fg21cqg,fg21jhep,fg24,fgo25,fgo24,cfg,fg26}. In this paper, for the first time, we use it in a strict $\hbar$ expansion parameter.

The paper is \new{organized as follows}. In section~\ref{sec:model} we formulates the loop expansion of the Dyson--Schwinger hierarchy. Section~\ref{sec:ren} deals with the response normalization, and Sec.~\ref{sec:spectrum} derives the resonance pole and residue integrals. Section~\ref{sec:universal} after that uses the dispersion relation to determine the mass dependence of the three functions and their flat-space limits for consistency. Sections~\ref{sec:numbers} and~\ref{sec:gravity} present the numerical analysis and its relation to quadratic $\mathcal{R ^2}$ gravity, respectively. Finally, we collect in the appendices the numerical methods, the perturbative DS-FRG identity, and the functional construction upto two loops.

\section{Scalar theory and strict DS expansion}\label{sec:model}

Let us consider a scalar on \new{a} de Sitter geometry with the \new{metric} signature
$(-,+,+,+)$ and curvature $\mathcal{R}=12H^2$; \new{the state is defined by continuation}
from the regular sphere $S^4$ of radius $H^{-1}$\footnote{We will neglect metric
fluctuations and semiclassical backreaction throughout.}. The Euclidean action is then given by
\begin{equation}
 S_E=\int_x\left[\frac12(\nabla\phi)^2+V(\phi)\right],
 \qquad V(\phi)=-j\phi+\frac q2\phi^2+\frac\lambda4\phi^4,
 \label{eq:action}
\end{equation}
where $\int_x=\int\dd^4x\sqrt{g_E}$ and $\lambda>0$. When comparing
backgrounds we write $q=m^2+\xi \mathcal{R}$. In mass units,
$[\phi]=[H]=1$, $[q]=2$, $[j]=3$ and $[\lambda]=0$; $\hbar$ denotes loops.
As known, $H$ is the Hubble rate, $g_E$ is the determinant of the Euclidean
metric, and $\nabla_E^2$ is its scalar Laplace--Beltrami operator.
The classical potential $V$ consists of a constant tilt $j$, a quadratic
mass $q$, and a quartic coupling $\lambda$; $m^2$ is the
curvature-independent mass parameter and $\xi$ is the nonminimal
curvature coupling to Ricci scalar $\mathcal{R}$. A subscript $E$ denotes Euclidean continuation
in the scalar. $M_0$ is the mass of the fluctuation.
We expand about a constant minimum $v_0$, defined by
\begin{equation}
 qv_0+\lambda v_0^3=j,\qquad M_0^2=q+3\lambda v_0^2>0.
\end{equation}
We restrict the spectral calculation to the principal series,
$s=M_0^2/H^2>9/4$, and define a parameter $\mu=\sqrt{s-9/4}$. At zero tilt the full symmetric path integral on the finite sphere has zero mean\new{, so the expansion about a selected saddle does not establish
exact spontaneous symmetry breaking at finite volume}.

Let us first start with the benchmark as motivated in Ref.~\cite{cfg}, 
\begin{equation}
 q=-(8H^2+M^2),\qquad j=8H^2M,\qquad \lambda=1.
 \label{eq:cfg}
\end{equation}
Here $M$ sets the scale of the benchmark couplings, while the
fluctuation mass $M_0$ is given by the curvature of the potential
at its classical minimum, so $M_0^2=V''(v_0)$. Then, the stationarity
condition $qv_0+v_0^3=j$ leads to the positive minimum and its fluctuation
mass is given by
\begin{equation}
 z=\frac{r+\sqrt{r^2+32}}{2},\qquad
 s\equiv\frac{M_0^2}{H^2}=-(8+r^2)+3z^2,
 \label{eq:tree}
\end{equation}
where we have introduced the
dimensionless variables $r=M/H$ and $z=v_0/H$\new{. The linear term shifts} the minimum and consequently \new{modifies} the fluctuation
mass. In order to make quantitative estimate for this effect, let us define $m_{\rm pot}^2=-q$. Using the
stationarity condition to get rid of $v_0^2$ from $V''(v_0)$ we get
\[
 M_0^2=2m_{\rm pot}^2+\frac{3j}{v_0}.
\]
The first term here is just the squared mass at either minimum of the un-tilted
potential with the same $q$ and $\lambda$. At $r=0.1$, the tilt raises
the squared mass by $3j/v_0\simeq 0.83\,H^2$, which is \new{approximately} $5.2\%$ of its
un-tilted value.

Equation~\eqref{eq:cfg} specifies the coupling values at this reference or benchmark
curvature point. \new{When taking curvature derivatives below, we keep the independent couplings in Eq.~\eqref{eq:action} fixed; in particular, $j$ retains its reference value.} 

We will henceforth use the symbols $Z[J]$ for the regulated Euclidean source-dependent partition
functional, $W[J]$ for its connected generating functional, and $v$ for
the field expectation value. The connected covariance is $D$, also
written $G_2$ which is the 2-point Green's function in the hierarchy of Dyson-Schwinger.
Let $W[J]=\hbar\log Z[J]$, $v=\delta W/\delta J$,
$D=\hbar\,\delta v/\delta J$, and
$G_{n+1}=\hbar\,\delta G_n/\delta J$ for the connected correlators.
Note that the auxiliary source $J$ is distinct from $j$.
Next, we perform an integration by parts in the regulated functional integral\new{, following Ref.~\cite{bms}}, which gives us
\begin{align}
 (-\nabla_E^2+q)v_x
 +\lambda(v_x^3+3v_xD_{xx}+G_{3,xxx})-j&=J_x,
 \label{eq:ds1}\\
 {\cal K}_xD_{xy}
 &=\hbar\delta_g(x,y)-3\lambda v_xG_{3,xxy}
                  -\lambda G_{4,xxxy}, \label{eq:ds2}\\
 {\cal K}_x&=-\nabla_E^2+q+3\lambda(v_x^2+D_{xx}).
\end{align}
Here the labels $x,y,z,u$ denote spacetime points. A repeated label
within a correlator is used to indicate the fact that the corresponding arguments
are evaluated at the same point. With $\int_y$ denoting integration
over the invariant volume element at $y$, the covariant delta
function is then defined to be $\int_y \delta_g(x,y)\,f(y)=f(x).$ The effective action $\Gamma[v]$ is just the Legendre transform of $W[J]$ as usual with respect to the source $J$. Its $n$-th functional derivative with
respect to the mean field $v$, denoted by $\Gamma^{(n)}$, is the 
one-particle-irreducible (1PI) $n$-point vertex. As usual, the
two-point vertex and the connected propagator $D$ then satisfy
\begin{equation}
 \int_z \Gamma^{(2)}(x,z)\,D(z,y)=\hbar\,\delta_g(x,y),
\end{equation}
or, in the operator notation, this is \new{written} as $D=\hbar(\Gamma^{(2)})^{-1}$.
The strict expansion then is
\begin{align}
 v&=v_0+\hbar v_1+\hbar^2v_2+\cdots,\\
 D&=\hbar G_0+\hbar^2G_1+\hbar^3G_2+\cdots,\\
 G_3&=\hbar^2T_0+\hbar^3T_1+\cdots,\qquad
 G_4=\hbar^3Q_0+\cdots.
 \label{eq:count}
\end{align}
The coefficients $v_i$ are mean-field shifts, while $G_i$ are the
successive coefficients of $D/\hbar$ elements. The symbols $T_i$ and $Q_0$
are coefficients of the connected three- and four-point functions;
$Q_0$ is unrelated to the residue function $\mathcal Q$ which we will describe below.
The connected three-point function thus contributes to the one-loop
two-point kernel. Its order in $\hbar$, rather than its number of
external legs, \new{determines} where it enters the hierarchy.

Next let us define $K_0=-\nabla_E^2+M_0^2$, $G_0=K_0^{-1}$,
and $C=G_0(x,x)$. Before subtractions, the first nontrivial
orders lead to the expressions
\begin{align}
 v_1&=-\frac{3\lambda v_0C}{M_0^2},\\
 T_{0,xyz}&=-6\lambda v_0\int_uG_{0,xu}G_{0,yu}G_{0,zu},\\
 G_1&=-G_0\HH_1G_0,\\
 \HH_1(x,y)&=(6\lambda v_0v_1+3\lambda C)\delta_g(x,y)
             -18\lambda^2v_0^2G_0(x,y)^2.
 \label{eq:h1}
\end{align}
Here $G_0(x,y)^2$ is a pointwise square, whereas operator products
include integrations. Renormalization \new{requires counterterms} at the same
order throughout these expressions.

The kernel $\mathcal H_1$ on the other hand is the one-loop correction to the inverse
propagator, as usual including the shifted mean as we saw above. The local cubic and quartic
vertices are given by $g_3=V'''(v_0)=6\lambda v_0$ and
$g_4=V''''(v_0)=6\lambda$, respectively.
The same result follows from
\begin{equation}
 \Gamma_1[\varphi]=\frac12\Tr\log K[\varphi]+S_1[\varphi],
 \qquad K=-\nabla_E^2+q+3\lambda\varphi^2.
 \label{eq:gamma1}
\end{equation}
Let $\varphi$ be an arbitrary background field, $K[\varphi]$ the classical
Hessian, and $G=K[\varphi]^{-1}$ the corresponding propagator. The
coefficient $\Gamma_1$ of $\hbar$ in the effective action is
$\Gamma_1=\tfrac12\Tr\log K+S_1$, where $S_1$ is the one-loop
counterterm functional. The trace includes integration over spacetime,
and a comma index denotes a functional derivative with respect to the
background field at the indicated point as per \new{usual} practice. Differentiating twice and
using $\delta G=-G(\delta K)G$ lead us to the following:
\begin{equation}
\Gamma_{1,ab}
 =\frac12\Tr\!\left(GK_{,ab}-GK_{,a}GK_{,b}\right)+S_{1,ab}.
\end{equation}
The first term in the trace gives the local tadpole, and the second
gives the nonlocal bubble. A further contribution arises because the
classical Hessian is evaluated at the shifted mean
$v=v_0+\hbar v_1+O(\hbar^2)$. Expanding its mass term
$q+3\lambda v^2$ gives $6\lambda v_0v_1$ in the coefficient of
$\hbar$. The point to note is that the mean shift enters the two-point kernel at the
same order in the expansion as in the tadpole and the bubble.

For a constant field $v$, the effective action reduces to
$\Gamma[v]=\Omega_4 U(v)$, where $\Omega_4=8\pi^2/(3H^4)$ is the
volume of the Euclidean four-sphere and $U$ is the effective potential
per unit volume. Primes on a potential depict ordinary derivatives
with respect to its field argument. A uniform variation of $v$
selects the zero external harmonic of the two-point kernel, whose
eigenvalue is $U''(v)$. 

\section{Renormalization and response normalization}\label{sec:ren}

 We use dimensional regularization with $d=4-2\epsilon$,
holding $H$ and the total tree-level fluctuation mass $M_0^2$ fixed
as $d\to4$. Before expressing the results in terms of the specified response
inputs we will use the reference \new{subtraction} prescription which basically subtracts the $1/\epsilon$
pole without an additional finite local counterterm.

Let $s=M_0^2/H^2$ and $u=\bar\mu/H$, where $\bar\mu$ is the
subtraction scale. The propagator index then satisfies $\nu^2=9/4-s$
in four dimensions. In the principal series we write $\nu=i\mu$,
with $\mu=\sqrt{s-9/4}$. It is convenient to define
$\Psi(s)=\psi(3/2+\nu)+\psi(3/2-\nu)$, where 
$\psi=\Gamma'/\Gamma$ is the digamma
function and $\Gamma$ is the Euler gamma function. The renormalized
coincident propagator $C_{\ren}$ and the zero-harmonic bubble
$b_0=\mathcal B(0)$ are then given by
\begin{equation}
 c(s,u)\equiv\frac{C_{\ren}}{H^2}
 =\frac{(s-2)\bigl[\Psi(s)-1-\log u^2\bigr]-3}{16\pi^2},
 \qquad
 b_0=-\left.\frac{\partial c}{\partial s}\right|_u .
 \label{eq:c}
\end{equation}
The finite constant $-3$ arises due to the dimensional continuation of
the propagator index at fixed $M_0^2$ and $H$. To evaluate $b_0$ at
$\bar\mu=M_0$, we first differentiate at fixed $u$ and then set
$u=\sqrt{s}$. Notably, the sign of $c$ depends on the subtraction prescription,
for instance, a negative renormalized value is compatible with a positive
regulated variance.

For an external spherical harmonic of degree $\ell=0,1,\ldots$, let
$w=\ell(\ell+3)$ depict its dimensionless Laplacian eigenvalue.
With $z=v_0/H$, the dimensionless inverse propagator then takes the form
\begin{align}
 g_b&=18\lambda^2z^2=\frac{g_3^2}{2H^2},
 \qquad
 A=\left(3\lambda-\frac{18\lambda^2z^2}{s}\right)c,
 \nonumber\\
 F(w)&\equiv\frac{\Gamma^{(2)}_\ell}{H^2}
      =w+s+\hbar\bigl[A-g_b\mathcal B(w)\bigr]+O(\hbar^2).
 \label{eq:F}
\end{align}
The local term $A$ includes both the tadpole and the shift of the
mean field. The equal-mass bubble $\mathcal B(w)$, given explicitly in
Eq.~\eqref{eq:bubble}, carries the
dependence of the one-loop correction on the external harmonic.
A uniform variation of the field determines and selects $w=0$, therefore the curvature
of the effective potential, $M_{\rm curv}^2=U''(v)$, satisfies the equation
\begin{equation}
 s_{\rm curv}\equiv\frac{M_{\rm curv}^2}{H^2}
 =F(0)=s+\hbar\Delta_0+O(\hbar^2),
 \qquad \Delta_0=A-g_b b_0 .
 \label{eq:curv}
\end{equation}

The complex pole squared mass in units of $H^2$, is denoted by $x_*$.
This is accounted for by continuing $F(w)$ to the resonance sheet and solving
$F(-x_*)=0$. At one loop the bubble is evaluated at the tree-level
pole, $w=-s-i0$. In the reference field normalization\footnote{Here the finite one-loop
kinetic counterterm $\delta Z_1$ (the coefficient of
$\hbar\,(\nabla\varphi)^2/2$ added to the action) is set to zero\new{.}}, the real
pole-curvature splitting is given by
\begin{equation}
 \operatorname{Re}x_*-s_{\rm curv}
 =-\hbar g_b\operatorname{Re}
   \bigl[\mathcal B(-s-i0)-\mathcal B(0)\bigr]+O(\hbar^2).
 \label{eq:rawsplit}
\end{equation}
A change of finite local counterterms can add
$\hbar(\alpha+\beta w)$ to $F(w)$, where $\alpha$ and $\beta$ are
real mass and kinetic coefficients of the action. The mass term contributes equally
at $w=0$ and $w=-s$ and hence cancels from the splitting. The kinetic
term vanishes at $w=0$ and shifts the splitting by $-\hbar\beta s$.
What this means is that the real splitting requires a specified field normalization.
The imaginary pole correction is independent of these real local
terms at one loop, and finite redefinitions of the input parameters
first affect it at $O(\hbar^2)$.

To fix the finite kinetic term that enters the pole-curvature
comparison, one may easily compare the response to a uniform source with the
response to the first nonuniform harmonic on the sphere. A second
input will then be needed to fix the curvature coupling $\xi$, since the term
$\xi \mathcal{R}\varphi^2/2$ vanishes in flat space. For this purpose, here we can use the variation of
the uniform two-point vertex with $\mathcal{R}$.

Let us begin by selecting a reference sphere with $\mathcal{R}_*=12H_*^2$ and prescribe the mean
field $v_*$. Then, the subscript $R$ on $U_R$, $F_R$, and
$\Gamma_R$ denotes the renormalized quantities in this response
prescription. At the reference point we will impose
\begin{align}
 U_R'(v_*;\mathcal{R}_*)&=0, &
 U_R''(v_*;\mathcal{R}_*)&=M_*^2,
 \nonumber\\
 U_R''''(v_*;\mathcal{R}_*)&=6\lambda_*, &
 \left.\partial_{\mathcal{R}} U_R''(\varphi;\mathcal{R})\right|_{\varphi=v_*,\,\mathcal{R}=\mathcal{R}_*}
 &=\varkappa_*,
 \label{eq:conditions}\\
 \frac{\Gamma^{(2)}_{R,\ell=1}-\Gamma^{(2)}_{R,\ell=0}}
      {4H_*^2}&=1. &&
 \label{eq:kincond}
\end{align}
Primes denote field derivatives, as usual. The first condition makes $v_*$
the mean at zero source. The next two prescribe the potential
curvature $M_*^2$ and the quartic coupling $\lambda_*$.
In particular, $6\lambda_*$ is the volume-normalized 1PI four-point
vertex with all external legs in the uniform mode.

The input $\varkappa_*$ specifies how the potential curvature changes
across a family of spheres as we see. To define it, we vary $\mathcal{R}$ while holding
the field at $v_*$, making sure to keep the couplings and subtraction scale
fixed. This partial derivative excludes the contribution from the
motion of the minimum. At a single curvature point, the quadratic term
determines only $m^2+\xi \mathcal{R}_*$ term. Its curvature response however supplies the
independent extra information which we need to distinguish $m^2$ and $\xi$.

The denominator in Eq.~\eqref{eq:kincond} is simply the spacing between the
first two eigenvalues of $-\nabla_E^2$ on the reference sphere,
$0$ and $4H_*^2$. This condition therefore fixes the field and source
normalization by assigning unit slope to the inverse propagator
between these two modes. Together, Eqs.~\eqref{eq:conditions}
and~\eqref{eq:kincond} locally determine $j$, $m^2$, $\lambda$,
$\xi$, and the field normalization order by order in $\hbar$ near
the massive saddle.

Next, let us \new{look} at one loop where the conversion from the reference subtraction scheme can be made
explicit. Let $U_1(\varphi,\mathcal{R})$ denote the UV-subtracted
coefficient of $\hbar$ in the reference effective potential (Appendix~\ref{app:conversion} for explicit detail). Then we 
choose the tree parameters to reproduce the prescribed inputs at
leading order. The finite correction to the potential will be given by
\begin{equation*}
 \hbar\,\delta V(\varphi,\mathcal{R})
 =\hbar\left[-\delta j\,\varphi
       +\frac12(\delta m^2+\mathcal{R}\delta\xi)\varphi^2
       +\frac14\delta\lambda\,\varphi^4\right].
\end{equation*}
For inputs kept fixed in the loop expansion,
Eq.~\eqref{eq:conditions} needs the first, second, and fourth
field derivatives of $U_1+\delta V$, as well as
$\partial_{\mathcal{R}}(U_1+\delta V)''$, to vanish at $(v_*,\mathcal{R}_*)$.
Expressing $\delta q=\delta m^2+\mathcal{R}_*\delta\xi$, one gets
\begin{align}
 \delta\lambda&=-\frac{U_1''''}{6}, &
 \delta q&=-U_1''-3v_*^2\delta\lambda,
 \nonumber\\
 \delta j&=U_1'+v_*\delta q+v_*^3\delta\lambda, &
 \delta\xi&=-\partial_{\mathcal{R}} U_1'',
 \nonumber\\
 \delta m^2&=\delta q-\mathcal{R}_*\delta\xi. &&
 \label{eq:finitect}
\end{align}
All derivatives are evaluated at the reference point with the
subtraction scale fixed as usual. If a particular response includes a prescribed
$O(\hbar)$ term, the matching equation sets the corresponding
derivative of $U_1+\delta V$ equal to the coefficient of that term as evident.

Let us denote $\Sigma_1(w)$ be the coefficient of $\hbar$ in the
dimensionless reference inverse propagator $F(w)$. The potential
counterterms contribute equally at $w=0$ and $w=4$, therefore they cancel
from Eq.~\eqref{eq:kincond}. The finite kinetic counterterm $\delta Z_1$ adds
$\hbar\,\delta Z_1w$ to $F(w)$, and Eq.~\eqref{eq:kincond} requires
\begin{equation}
 \delta Z_1=-\frac{\Sigma_1(4)-\Sigma_1(0)}{4}
          =\frac{g_b}{4}\bigl[\B(4)-\B(0)\bigr].
 \label{eq:finiteZ}
\end{equation}
\new{Having} committed to this choice, the uniform response and the resonance pole then can 
be easily compared in the same field normalization.

For the curvature benchmark value as discussed above, Eq.~\eqref{eq:kincond} can be imposed directly on
the inverse propagator $F(w)$. Needless to say, this is calculated in the reference scheme.
The required normalization factor is just the slope of $F$ between the
uniform mode ($w=0$) and the first nonuniform mode ($w=4$),
\[
 N\equiv\frac{F(4)-F(0)}{4}
   =1+\hbar n_1+O(\hbar^2),\qquad
 n_1=-\frac{g_b}{4}d_4,\qquad d_4\equiv\B(4)-\B(0).
\]
In the reference scheme, $n_1=-\delta Z_1$ with $\delta Z_1$ given by
Eq.~\eqref{eq:finiteZ}. Writing the same theory in terms of
$\phi_R=\sqrt{N}\,\phi$ and $J_R=J/\sqrt{N}$ preserves the source
coupling and gives $F_R(w)=F(w)/N$. The normalized inverse propagator
and its static value consequently have the exact ratio given below:
\begin{equation}
 F_R(w)=\frac{4F(w)}{F(4)-F(0)},\qquad
 s_C\equiv F_R(0)=\frac{4F(0)}{F(4)-F(0)}.
 \label{eq:invariantresponse}
\end{equation}
It is important to note that both the ratios are invariant under a constant field rescaling:
$\phi\mapsto\varrho\phi$ multiplies every eigenvalue of $F$ by $\varrho^{-2}$.
Thus $M_C^2=H^2s_C$ is just a measure of the inverse response to a uniform source
in a normalization fixed by the first two Euclidean harmonics.

For a stable excitation, the on-shell normalization fixes the field scale
by assigning unit residue to the propagator pole. For a resonance,
the residue is generally complex, while a real rescaling of a Hermitian
field can change only its magnitude as \new{is well known}. The Euclidean prescription \new{can} be used to fix
the field scale through the real slope $N$. After this, the above ratios in
Eq.~\eqref{eq:invariantresponse} can be estimated.

Let us next try to express the one-loop result in this normalization. We will subtract from
the bubble the linear function that agrees with it at $w=0$ and $w=4$,
\begin{equation}
 \B_R(w)\equiv\B(w)-\B(0)-\frac{w}{4}d_4 .
 \label{eq:BR}
\end{equation}
By construction, $\B_R(0)=\B_R(4)=0$. When we expand the term
$F(w)/N$ consistently through first order in $\hbar$ we will get
\begin{equation}
 F_R(w)=w+s_C-\hbar g_b\B_R(w)+O(\hbar^2),\qquad
 s_C=s+\hbar(\Delta_0-sn_1)+O(\hbar^2).
 \label{eq:FR}
\end{equation}
Once this is got, we know that the value at $w=0$ will fix the static mass. The term proportional
to $\B_R(w)$ \new{gives} the departure from the linear dependence which is fixed
by the two normalization points.

For any one-loop correction $\sigma(w)$, the corresponding subtraction
evaluated at the tree-level pole $w=-s$ \new{leads} to
\begin{equation}
 \sigma(-s)-\sigma(0)+\frac{s}{4}\bigl[\sigma(4)-\sigma(0)\bigr].
 \label{eq:poly}
\end{equation}
This expression vanishes for every local term of the form
$\sigma(w)=\alpha+\beta w$, including both a finite mass counterterm and
a finite kinetic counterterm. Continuing Eq.~\eqref{eq:FR} to the
resonance sheet \new{thereby} leads to the real pole-curvature splitting in the theory, given by
\begin{equation}
 \operatorname{Re}x_*-s_C
 =-\hbar g_b\,\operatorname{Re}\B_R(-s-i0)+O(\hbar^2).
 \label{eq:responsesplit}
\end{equation}
At matched inputs, as we can easily note, this splitting is independent of the finite local
subtractions allowed in the renormalizable scalar theory. 

Within the one-loop contribution, replacing $s$, the mean field,
and the quartic coupling by their matched response values, this changes
the result only at $O(\hbar^2)$ order. Therefore, for simplicity, we will use their tree-level values
in the numerical tables throughout.

\section{Spectral continuation and resonance data}\label{sec:spectrum}

\subsection{Curvature-exact bubble}
The pole condition discussed in Sec.~\ref{sec:ren} requires the bubble at a complex
external harmonic. A spectral representation provides this continuation
directly. On the Euclidean sphere the Laplacian has eigenvalues
$H^2 L(L+3)$ with multiplicities $\mathcal N_L=(L+1)(L+2)(2L+3)/6$. In position
space, exploiting de Sitter invariance we can write the free propagator as a
function of a single invariant $\mathcal Z$, with $\mathcal Z=1$ at coincidence.
In units of $H$, let $\widehat G_\kappa(\mathcal Z)$ denote the propagator with
squared mass $9/4+\kappa^2$. The bubble contains the product of two
propagators of index $\mu$. For principal-series masses this product
admits the following K\"all\'en--Lehmann (KL) decomposition into free
propagators \cite{kl}:
\begin{equation}
 \widehat G_\mu(\mathcal Z)^2
   =\int_0^\infty\dd\kappa\,\rho_2(\kappa;\mu)\widehat G_\kappa(\mathcal Z).
\end{equation}
With positive-half-axis measure,
\begin{align}
 \rho_2(\kappa;\mu)
 &=\frac{\kappa\sinh(\pi\kappa)}
 {16\pi^{9/2}\Gamma(3/2)|\Gamma(3/2+i\kappa)|^2}
 \left|\Gamma\left(\frac34+\frac i2(\kappa+2\mu)\right)\right|^2
 \nonumber\\
 &\quad\times
 \left|\Gamma\left(\frac34+\frac{i\kappa}{2}\right)\right|^4
 \left|\Gamma\left(\frac34+\frac i2(\kappa-2\mu)\right)\right|^2.
 \label{eq:rho}
\end{align}
Note that our positive-half-axis measure is twice the even full-axis measure in
Ref.~\cite{kl}. It is positive for $\kappa>0$ and approaches
$\kappa/(8\pi^2)$ in the ultraviolet (UV). The renormalized bubble is then given by
\begin{equation}
 \B(w)=b_0+\int_0^\infty\dd\kappa\,\rho_2(\kappa;\mu)
 \left[\frac1{\kappa^2+9/4+w}-\frac1{\kappa^2+9/4}\right].
 \label{eq:bubble}
\end{equation}
The integrand falls as $\kappa^{-3}$ and retains the full
$H^2/M_0^2$ dependence. The second subtraction in \eqref{eq:BR} will fix
normalization rather than removing a further one-loop UV divergence.
Extension to the complementary series can require discrete spectral
terms\new{; see} Ref.~\cite{kl}.

\subsection{Sheet, pole, and residue}
The denominator in Eq.~\eqref{eq:bubble} produces a cut along
$w\leq-9/4$. To approach its lower edge, one may set $w=-x-i0$ with
$\kappa_x=\sqrt{x-9/4}$ for $x>9/4$. The identity
$(y-i0)^{-1}=\operatorname{PV}(1/y)+i\pi\delta(y)$ separates the
principal value from the contribution at $\kappa=\kappa_x$, which can be expressed as
\begin{equation}
 \operatorname{Im}\B(-x-i0)=\frac{\pi\rho_2(\kappa_x;\mu)}{2\kappa_x}>0 .
 \label{eq:im}
\end{equation}
Continuing this boundary value through the cut selects the sheet on
which the positive-frequency pole yields a decaying contribution \footnote{
This is the retarded prescription for the
Euclidean state, see detail in Ref. \cite{jlr}}. The real subtraction polynomial in
$\B_R$ leaves the discontinuity unmodified.

The pole $x_*$ is defined by $F_R(-x_*)=0$\new{, in the spirit of the pole-residue construction of Ref.~\cite{mms}}. Its residue follows from
the inverse slope, $Z_R=1/F_R'(-x_*)$, with the overall covariance
factor $\hbar$ removed. Since the shift $x_*-s$ is already of order
$\hbar$, the bubble and its derivative can be evaluated at the
tree-level pole. Through one loop this becomes
\begin{align}
 x_*&=s_C-\hbar g_b\B_R(-s-i0)+O(\hbar^2),\label{eq:pole}\\
 Z_R&=1+\hbar g_b\B_R'(-s-i0)+O(\hbar^2).
 \label{eq:res}
\end{align}
The residues $Z_*$ and $Z_R$ multiply the simple pole of the propagator
in the reference and response normalizations, respectively.
The prime acts on the external variable $w$ at fixed internal mass,
mean and scale. Equivalently, $Z_R=NZ_*$ through the same order.
The residue is dependent on the interpolating-field normalization. This when
complex, has no probability interpretation. The pole is unmodified by
the consistent field rescaling.

\subsection{Line shape and temporal damping}
Let $t=9/4+\kappa^2$ and
$\eta(t)=\hbar g_b\pi\rho_2(\kappa;\mu)/(2\kappa)$.
Here $t$ is the dimensionless spectral squared mass and $\eta(t)$ the
absorptive term in the inverse kernel. The function $\rho_R$ below
is the spectral density of the response-normalized interacting propagator,
with the overall covariance factor $\hbar$ excluded.
Keeping the one-loop denominator in the narrow resonance region leads to
\begin{equation}
 \rho_R(\kappa)\simeq
 \frac{\hbar g_b\rho_2(\kappa;\mu)}
 {[s_C-t-\hbar g_b\operatorname{Re}\B_R(-t-i0)]^2+\eta(t)^2}.
 \label{eq:line}
\end{equation}
Here the factor $2\kappa$ converts the discontinuity of $1/F_R$ from
a density in $t$ to a density in $\kappa$. Positivity follows from
$\rho_2\geq0$. As we can easily see, when the interaction vanishes the peak tends to a
single-mass delta function. However near the peak the detuning and the
absorptive term become comparable, which is why both are retained in
the denominator of Eq.~\eqref{eq:line}. The pole and its residue,
in contrast, are extracted order by order from Eqs.~\eqref{eq:pole}
and \eqref{eq:res}. 

Writing $x_*=(m_{\rm res}/H-i\Gamma_{\rm par}/(2H))^2$ and
$x_*=s+\hbar p_1$ leads to
\begin{align}
 \frac{m_{\rm res}}H&=\sqrt s+
             \frac{\hbar\operatorname{Re}p_1}{2\sqrt s},\\
 \frac{\Gamma_{\rm par}}H&=-\frac{\hbar\operatorname{Im}p_1}{\sqrt s},
 \qquad
 \frac{\gamma_{\rm amp}}H
       =-\frac{\hbar\operatorname{Im}p_1}{2\sqrt{s-9/4}}.
 \label{eq:width}
\end{align}
The two rates here describe different aspects of the same pole.
$\Gamma_{\rm par}$ parametrizes the imaginary part of its complex mass.
The late-time amplitude contains the factor
$a^{-3/2}\exp[-iH\sqrt{x_*-9/4}\,\Delta t]$, where $a$ is the scale
factor and $\Delta t$ is the elapsed cosmic time. Expanding the square
root gives the additional decay rate $\gamma_{\rm amp}$ on top of
the geometric dilution $a^{-3/2}$. The distinction between the two
rates is determined by $9/4$ in the de Sitter mode frequency as seen.

One may apply Stirling's \new{formula} to \eqref{eq:rho} which will then lead to
\begin{align}
 \rho_2(\mu;\mu)&\sim\frac{\sqrt3\,\mu}{8\pi^2}e^{-\pi\mu},\\
 -\operatorname{Im}x_*&\sim
       \hbar g_b\frac{\sqrt3}{16\pi}e^{-\pi\mu}.
 \label{eq:asym}
\end{align}
The numerator Gamma factors have imaginary parts
$3\mu/2,\mu/2,\mu/2,-\mu/2$; their squared-modulus product
is asymptotically $4\sqrt3\pi^4\mu^2e^{-3\pi\mu}$.
Combining it with the denominator and $\sinh(\pi\mu)$ gives
\eqref{eq:asym}.
The prefactor here depicts the normalization and asymptotics against the
established decay picture \cite{bros,jlr}. As expected this leads to the well known exponential suppression.

\section{Dispersive response and the flat limit}\label{sec:universal}

\subsection{A twice-subtracted dispersion relation}
In Section~\ref{sec:spectrum} we \new{expressed} the pole and residue in terms
of $\B_R$ and its first derivative. In order to appreciate which part of the spectral
integral survives the response normalization, \new{we apply} both subtractions
to the integrand before continuing in $w$. With $t=\kappa^2+9/4$,
the identity
\begin{equation}
 \frac1{t+w}-\frac1t+\frac{w}{t(t+4)}
 =\frac{w(w-4)}{t(t+4)(t+w)}
\end{equation}
converts \eqref{eq:BR} into
\begin{equation}
 \B_R(w)=w(w-4)\int_0^\infty
 \frac{\rho_2(\kappa;\mu)\,\dd\kappa}
 {t(t+4)(t+w)}.
 \label{eq:dispersion}
\end{equation}
The integral is UV convergent. Its prefactor makes sure that both zeros occur at the
normalization points. The subtracted bubble is positive for real Euclidean $w>4$ and
negative for $0<w<4$. At fixed $w=-s-i0$, its real part is a principal
value and its imaginary part equals that of the original bubble.

Explicitly,
\begin{align}
 \operatorname{Re}\B_R(-s-i0)
 &=s(s+4)\,\operatorname{PV}\int_0^\infty
 \frac{\rho_2(\kappa;\mu)\,\dd\kappa}{t(t+4)(t-s)},\\
 \operatorname{Im}\B_R(-s-i0)&=\frac{\pi\rho_2(\mu;\mu)}{2\mu}.
\end{align}
The second equality is obtained using $s=\mu^2+9/4$.
The same spectral kernel thus determines dispersion and absorption.
The subtraction points fix the local information, leaving no independent
mass polynomial in the integral. Spectral positivity on the other hand fixes the sign of
absorption, however it does not by itself fix the principal-value real part.

A potential-only truncation determines $F_R(0)$ but misses the
spectral integral at the pole. A derivative expansion describes the
Euclidean kernel near its expansion point; continuing to a pole also
requires substantial controlled evaluation and tracking over its nonlocal dependence. The response subtraction
keeps that dependence explicitly.

\subsection{Universal mass-dependent functions}
At fixed internal mass, the mean and quartic coupling enter the one-loop
nonlocal term only through $g_b=18\lambda^2z^2$ as expected. We can separate this
factor by using a definition
\begin{align}
 \mathcal D(\mu)&=16\pi^2\operatorname{Re}\B_R(-s-i0),\label{eq:universalfirst}\\
 \mathcal Q(\mu)&=-16\pi^2s\operatorname{Re}\B_R'(-s-i0),\\
 \mathcal W(\mu)&=\frac{\pi\rho_2(\mu;\mu)}{2\mu}.
 \label{eq:universal}
\end{align}
The comparison in a fixed response normalization is then simply given by
\begin{align}
 \operatorname{Re}x_*-s_C
 &=-\frac{\hbar g_b}{16\pi^2}\mathcal D(\mu),\label{eq:resultsfirst}\\
 \operatorname{Re}Z_R-1
 &=-\frac{\hbar g_b}{16\pi^2s}\mathcal Q(\mu),\\
 -\operatorname{Im}x_*&=\hbar g_b\mathcal W(\mu).
 \label{eq:universalresults}
\end{align}
These equations separate the matched static response $s_C$ from the
spectral information needed to predict the pole. At a given $\mu$,
the value, slope and discontinuity of a single bubble determine
$\mathcal D$, $\mathcal Q$ and $\mathcal W$, respectively. Varying
$\mu$ basically leads to several spectral kernel values \new{across different} masses.

\begin{figure}[tb]
\centering
\includegraphics[width=.48\textwidth]{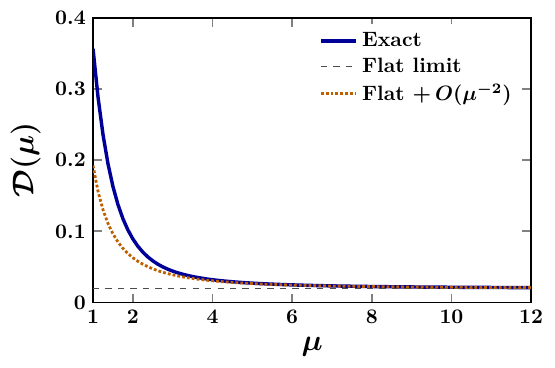}
\includegraphics[width=.48\textwidth]{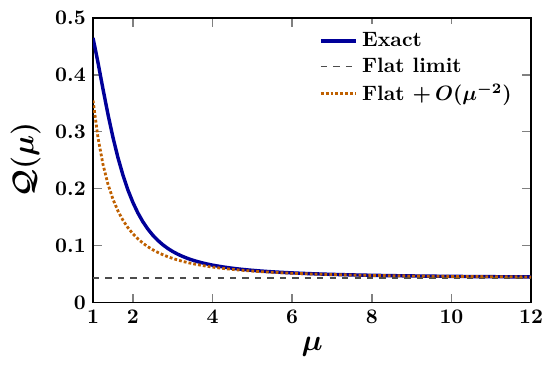}
\caption{The dispersive and residue functions defined in
\eqref{eq:universalfirst}-\eqref{eq:universal}, evaluated from the de Sitter spectral density
(solid lines). Dashed lines are the independent flat-space limits
\eqref{eq:flatfirst}-\eqref{eq:flatconstants}. Dotted lines show the flat
limits plus the leading $1/\mu^2$ curvature corrections,
Eqs.~\eqref{eq:Dcurvature} and \eqref{eq:Qcurvature}.
The coupling and mean-field factor $g_b$
has been removed. The scan samples the mass dependence of the kernel,
not a fixed-coupling cosmological evolution.}\label{fig:dispersive}
\end{figure}

Figure~\ref{fig:dispersive} shows $\mathcal D$ and $\mathcal Q$
for $1\leq\mu\leq12$. Both are positive
on this interval and approach nonzero constants at large mass. For
$g_b>0$, the pole squared mass is thereby below the normalized
potential curvature and the real residue is below unity at this order.
Note that these signs are numerical results on the displayed interval.  This is not generic for all principal-series masses. Unlike the two real response
functions, $\mathcal W$ vanishes exponentially in the flat limit. Also \new{note} that on the
same interval, it falls from $9.6\times10^{-4}$ at $\mu=1$ to
$1.5\times10^{-18}$ at $\mu=12$; the large-mass form
$\sqrt3\,e^{-\pi\mu}/(16\pi)$ of Eq.~\eqref{eq:asym} basically overestimates it by
$55\%$ at $\mu=1$, $13\%$ at $\mu=2$, about $3.1\%$ at $\mu\simeq3.82$,
and less than $0.7\%$ at $\mu=8$. The relative error falls off roughly
as $1/\mu^2$. This means that small absorption can therefore coexist with a real response that still
differs appreciably from its flat limit which is intriguing.

Let us understand the perturbative control which requires small local and nonlocal corrections
relative to their leading values. The size of $\mathcal W$ alone does
not test convergence of the real self-energy. Near $\mu=0$,
differentiation at the endpoint of the principal-series cut may not be compatible with the pole expansion; therefore, our scan avoids that limit.

\subsection{Independent flat-space calculation}
To check the dispersive terms independently, let us take $H\to0$ at fixed
positive internal mass $m$ and cubic coupling $g_3=6\lambda v_0$.
Then $s=m^2/H^2\to\infty$, the response point $4H^2$ tends to zero
physical momentum, and the finite-difference normalization becomes a
zero-momentum derivative condition. Feynman parametrization of the
flat-space equal-mass bubble at Euclidean momentum $p_E$ will lead to
\begin{equation}
 B_{\rm flat}(p_E^2)-B_{\rm flat}(0)
 =-\frac{1}{16\pi^2}\int_0^1\dd\theta\,
 \log\left[1+\theta(1-\theta)\frac{p_E^2}{m^2}\right].
\end{equation}
The variable $\theta\in[0,1]$ in this subsection is a Feynman parameter,
$p_E^2$ is the Euclidean momentum squared, and $m$ is the fixed positive
internal fluctuation mass, rather than the bare mass parameter in $q$.
The bubble $B_{\rm flat}$ is dimensionless needless to say.
Subtracting its derivative at zero yields
\begin{equation}
 B_{{\rm flat},R}(p_E^2)
 =\frac{1}{16\pi^2}\int_0^1\dd\theta
 \left\{-\log[1+\theta(1-\theta)y]+\theta(1-\theta)y\right\},
 \quad y=p_E^2/m^2.
 \label{eq:flatbubble}
\end{equation}
The pole here is evaluated at $y=-1$, below the two-particle threshold
$y=-4$. There is no absorptive part here as evident. The elementary integrals
needed for the real corrections are given below
\begin{align}
 \int_0^1-\log[1-\theta(1-\theta)]\,\dd\theta
 &=2-\frac{\pi}{\sqrt3},\\
 \int_0^1\frac{\theta(1-\theta)}{1-\theta(1-\theta)}\,\dd\theta
 &=\frac{2\pi}{3\sqrt3}-1,
 \qquad \int_0^1\theta(1-\theta)\,\dd\theta=\frac16 .
\end{align}
It follows that
\begin{align}
 \mathcal D(\infty)&=\frac{11}{6}-\frac{\pi}{\sqrt3}
                  \simeq0.0195,\label{eq:flatfirst}\\
 \mathcal Q(\infty)&=\frac{2\pi}{3\sqrt3}-\frac76
                  \simeq0.0425 .
 \label{eq:flatconstants}
\end{align}
These constants provide a check independent of the de Sitter spectral
quadrature. At $\mu=48$ the numerical results differ by less than
$0.4\%$, owing to the remaining finite-curvature correction. This means the estimates are robust.

Restoring dimensions, $H^2g_b=g_3^2/2$, so the flat limit of the
real splitting is
\begin{equation}
 m_{\rm pole}^2-M_C^2
 =-\frac{\hbar g_3^2}{32\pi^2}
 \left(\frac{11}{6}-\frac{\pi}{\sqrt3}\right)+O(\hbar^2).
 \label{eq:flatphysical}
\end{equation}
Here $m_{\rm pole}^2\equiv H^2\operatorname{Re}x_*$ is the real pole squared
mass and $M_C^2=H^2s_C$ the normalized static response, both in physical units.
Absorption instead vanishes as $g_3^2 e^{-\pi m/H}$. The real splitting
comes then from virtual two-particle propagation after the response
subtractions. It survives \new{even} when the on-shell decay channel closes, so a
small width does not justify replacing the pole mass by the potential
curvature.

\subsection{Leading analytic curvature corrections}
For the specified response subtraction, the heavy-mass expansion is given by
\begin{align}
 \mathcal D(\mu)&=\frac{11}{6}-\frac{\pi}{\sqrt3}
 +\frac{1}{\mu^2}\left(\frac{4\pi}{9\sqrt3}-\frac{19}{30}\right)
 +O(\mu^{-4}),\label{eq:Dcurvature}\\
 \mathcal Q(\mu)&=\frac{2\pi}{3\sqrt3}-\frac76
 +\frac{1}{\mu^2}\left(\frac{8\pi}{9\sqrt3}-\frac{13}{10}\right)
 +O(\mu^{-4}).\label{eq:Qcurvature}
\end{align}
We denote the coefficients of $1/\mu^2$ in $\mathcal D$ and
$\mathcal Q$ by $d_1$ and $q_1$, respectively.
Thus $d_1\simeq0.173$ and $q_1\simeq0.312$, see
Appendix~\ref{app:curvature} for the derivation of these coefficients from the
short-distance propagator and spherical harmonic transform, without
fitting the mass scan. 

\section{A tilted-quartic benchmark}\label{sec:numbers}

Let us study the benchmark curvature motivated in the earlier sections. For that, we need to evaluate the three functions for the parameters of
Eq.~\eqref{eq:cfg}. At $r=0.1$ and $\lambda=1$, the classical minimum
gives $z\simeq2.879$, $s\simeq16.85$ and $\mu\simeq3.82$.
Three bubble values are good enough to compare the pole position with the
static response in the two field normalizations:
\begin{align}
 \B(4)-\B(0)&\simeq-2.80\times10^{-4},\\
 \operatorname{Re}[\B(-s-i0)-\B(0)]&\simeq1.39\times10^{-3},\\
 \operatorname{Im}\B(-s-i0)&\simeq2.04\times10^{-7}.
\end{align}
The real bubble difference at the pole gives the reference splitting.
Normalizing the response adds $s[\B(4)-\B(0)]/4$ to this difference.
The two terms have opposite signs at the benchmark, which accounts for
the smaller splitting in the right column of Table~\ref{tab:matched}.
The pole itself is common to both columns. Let us set $\hbar=1$ after the
expansion. At this mass, approximately $\mathcal D\simeq0.0332$ and
$\mathcal Q\simeq0.0681$, respectively $1.70$ and $1.60$ times
their flat limits. This means that the curvature thus has a sizable effect on dispersion
even where the absorptive shift is already small.

\begin{table}[tb]
\caption{One-loop benchmark in the reference normalization
($\delta Z_1=0$) and in the response normalization of
Eq.~\eqref{eq:kincond}. Both columns use the same scalar inputs. The residue $Z$ is $Z_*$ in
the reference column and $Z_R$ in the response-normalized column.}
\label{tab:matched}
\begin{ruledtabular}
\begin{tabular}{lrr}
Quantity & Reference & Response normalized\\
\hline
Curvature squared mass$/H^2$ &17.4412&17.2651\\
$\operatorname{Re}x_*$ &17.2337&17.2337\\
Pole-curvature splitting$/H^2$ &$-0.2075$&$-0.0314$\\
$\operatorname{Im}x_*$ &$-3.05\times10^{-5}$&$-3.05\times10^{-5}$\\
$\operatorname{Re}Z$ &0.9857&0.9962\\
$\operatorname{Im}Z$ &$-1.12\times10^{-5}$&$-1.12\times10^{-5}$\\
\end{tabular}
\end{ruledtabular}
\end{table}

The conversion gives $n_1\simeq0.0105$. Rescaling the source \new{naturally} changes
the curvature response while leaving the resonance fixed, see
Appendix~\ref{app:conversion} for detail. For the corresponding same-theory
inputs, $v_R/H\simeq2.956$ and $U_R''''/6\simeq1.141$. Matching the
quartic vertex is part of this conversion. Its $14\%$ correction also
shows why the small mass correction is not a complete error estimate.
To fix the remaining input, we extend the reference benchmark locally
as $m^2=-M^2$, $\xi=-2/3$ and fixed $j=8H_*^2M$, with
$\bar\mu=M_0(\mathcal{R}_*)$ kept constant while differentiating.
This yields $\varkappa_*\simeq-0.714$ in the same response normalization.
Together with $v_R$, $s_C$, $\lambda_R^{(0)}$, and the unit harmonic
slope, this gives a complete local set of response inputs which we aspired for.
This fixes the benchmark's local curvature response. The scan in
Sec.~\ref{sec:universal} then is just a variation of the internal mass of the
spectral kernel and nothing else.

The pole parameters of \eqref{eq:width} are \new{given} by
\begin{equation}
 \frac{m_{\rm res}}H\simeq4.1516,\quad
 \frac{\Gamma_{\rm par}}H\simeq7.42\times10^{-6},\quad
 \frac{\gamma_{\rm amp}}H\simeq3.98\times10^{-6}.
\end{equation}
\new{For comparison, the unexpanded square root of $\operatorname{Re}x_*=17.2337$ is $4.1514$; the difference is of higher order in $\hbar$.}

The factor $g_b/(16\pi^2)\simeq0.945$ alone may overestimate the relative
cubic loop strength. The subtracted response also contains the small
function $\mathcal D$, while self-energy power counting at the mass
scale involves the full
\begin{equation}
 \epsilon_3=\frac{g_3^2}{16\pi^2M_0^2}
 =\frac{2g_b}{16\pi^2s}\simeq0.112,\qquad
 \epsilon_4=\frac{g_4}{16\pi^2}
 =\frac{6\lambda}{16\pi^2}\simeq0.0380.
\end{equation}
The quantities $\epsilon_3$ and $\epsilon_4$ are dimensionless cubic
and quartic loop-counting parameters at the fluctuation-mass scale.
At $\hbar=1$, a rough two-loop estimate for a self-energy divided by
$M_0^2$ will have terms of order $\epsilon_3^2\simeq1.26\times10^{-2}$,
$\epsilon_3\epsilon_4\simeq4.3\times10^{-3}$, and $\epsilon_4^2\simeq1.4\times10^{-3}$,
before numerical coefficients and logarithms. This suggests a
percent-level absolute scale in units of $M_0^2$. However this does not lead to any calculated two-loop shift. It also does not \new{give} an uncertainty
bound as well. Therefore this itself does not establish higher-order control of the small
subtracted splitting or the exponentially small width.
We refer the reader to Appendix~\ref{app:reference} which accumulates \new{all} the reference-subtraction
benchmark, its flat-loop comparison and scale variation.

\section{Matching to quadratic $\mathcal{R} ^2$ gravity}\label{sec:gravity}

\new{To identify the excitation of the benchmark}
with a scalaron one must also match the gravitational
vacuum and the kinetic term of the fluctuating field.
Consider first the vacuum of the Jordan-frame action \new{of Starobinsky-type inflation \cite{starobinsky,sf}}
\begin{equation}
 S_g=\frac{\Mpl^2}{2}\int\sqrt{-g_J}
 \left(\mathcal{R}_J-2\Lambda+\frac{\mathcal{R}_J^2}{6M^2}\right)\dd^4x,
\end{equation}
Here $S_g$ is the gravitational action, $\Mpl$ the reduced Planck mass,
$\Lambda$ the cosmological constant, and $g_J$ the Jordan-frame metric
(with its determinant understood in the integration measure).
The operator $\Box_J$ is the Jordan-frame scalar d'Alembertian.
The vacuum trace equation is usually given by
\begin{equation}
 -\mathcal{R}_J+4\Lambda+M^{-2}\Box_J\mathcal{R}_J=0.
\end{equation}
Here $\mathcal{R}_J$ is the Jordan-frame Ricci scalar. In this section
the subscript $E$ denotes the Einstein frame rather than Euclidean
continuation. A
classical vacuum with constant curvature \new{therefore has}
$\mathcal{R}_J=4\Lambda$. With $F_0=1+4\Lambda/(3M^2)$ and
$g_E=F_0g_J$,
\begin{align}
 H_E^2&=\Lambda/(3F_0),& M_s^2&=M^2/F_0,\\
 r_E^2&=r_J^2+4,& M_s^2/H_E^2&=r_J^2=r_E^2-4,
\end{align}
where $H_J$ and $H_E$ are the Jordan- and Einstein-frame Hubble rates,
$r_J=M/H_J$, $r_E=M/H_E$, and $M_s$ is the mass of the canonical
scalaron at the vacuum. An important point to note is that for $\Lambda>0$ these relations require
$r_E>2$ and give the Einstein-frame Ricci scalar $\mathcal{R}_E=12\Lambda M^2/(3M^2+4\Lambda)<3M^2$.
Interpreting the benchmark value $0.1$ as $r_E$ would therefore
place it outside the classical de Sitter vacuum branch. Interpreted
instead as $r_J$, it gives the standard scalaron with
$M_s^2/H_E^2=r_J^2=0.01$, far below the benchmark value
$s\simeq16.9$ and outside the principal series. On the actual vacuum
the scalaron is therefore light, and the heavy fluctuation studied in
the preceding sections is not the scalaron of this vacuum.

Let us look at the kinetic term, we will realise it imposes a second matching condition. At $\Lambda=0$
the field map of Ref.~\cite{cfg} relates the canonical scalaron
$\chi$ to the benchmark field variable through
$\phi=M(e^{-b\chi}-1)$, with $b=\sqrt{2/3}/\Mpl$. Substitution gives
\begin{equation}
 -\frac12(\nabla\chi)^2
 =-\frac{(\nabla\phi)^2}{2b^2(M+\phi)^2},\qquad \phi>-M.
\end{equation}
The kinetic term is field dependent. Making it canonical while keeping
the same potential defines a different scalar theory as usual practice. Quantum matching
also involves the sources, measure and counterterms, see Ref.~\cite{ruf} \new{for details}.
Thus the coefficients of Ref.~\cite{cfg} motivate our scalar benchmark but
it will not turn its pole into a gravitational prediction.

On the actual canonical vacuum,
$g_3=-3bM_s^2$ and $g_4=7b^2M_s^2$. Keeping only scalar loops
would give, in the same reference subtraction, in terms of
\begin{equation}
 x_{*,\chi}=s_\chi+\hbar(bH_E)^2
 \left[-s_\chi c_\chi-\frac92s_\chi^2\B_\chi(-s_\chi-i0)\right],
 \quad s_\chi=M_s^2/H_E^2 .
\end{equation}
The subscript $\chi$ means that the same scalar-loop functions are
evaluated at the scalaron inputs: $c_\chi=C_{\chi,\ren}/H_E^2$,
$\mathcal B_\chi$ is its equal-mass bubble, and $x_{*,\chi}$ its
dimensionless pole squared mass. The vertices $g_3$ and $g_4$ here are
derivatives of the canonical scalaron potential at its vacuum.
At fixed dimensionless mass ratios, scalar loops carry the usual suppression
$(bH_E)^2\sim H_E^2/\Mpl^2$. Graviton and mixed loops can contribute
at the same gravitational order, making this scalar-only expression
incomplete; possible infrared enhancements also require further assessment.
For $s_\chi$ outside the principal series, the bubble requires the
appropriate spectral continuation as well. The expression cannot be applied
unchanged to every $s_\chi>0$.

\section{Conclusions}
The mass of a heavy field in de Sitter space is not the same curvature of its effective potential, even when the field is in a narrow resonance state. For a massive scalar with a nonzero mean on de Sitter spacetime, we showed that the one-loop Dyson--Schwinger expansion determines the response
to a uniform source aas well as the position of a propagator pole. Their
comparison requires a field normalization. Fixing the slope between
the first two spherical harmonics gets rid of the local mass and kinetic
subtraction ambiguities from the pole-response splitting at matched
inputs. The remaining contribution is given by the twice-subtracted bubble in
Eq.~\eqref{eq:dispersion}.

Its spectral density carries the information rgarding the real splitting, the residue and the width at one loop with full curvature dependence, Eqs.~\eqref{eq:resultsfirst}--\eqref{eq:universalresults}. The large-mass limits lead us to the main results: the splitting tends to the finite flat-space value of Eq.~\eqref{eq:flatphysical}, whereas the absorptive shift is exponentially suppressed, Eq.~\eqref{eq:asym}.
Moreoever, the absorption vanishes as the flat-space decay channel closes, whereas
the virtual bubble still contributes to the real pole and its residue.
As an illustrative example in quadratic $\mathcal{R} ^2$ gravity, curvature raises $\mathcal D$ and $\mathcal Q$ to $1.70$ and $1.60$ times their flat values, see Eqs.~\eqref{eq:Dcurvature}-\eqref{eq:Qcurvature} with the coefficients $d_1\simeq0.173$ and $q_1\simeq0.312$.

The pole lies $0.0314\,H^2$ below the normalized
static squared mass, while the imaginary part of the pole squared mass
is $-3.05\times10^{-5}H^2$. Therefore as evident, a small width can  coexist with
appreciable curvature dependence of the dispersive functions. Since cosmological-collider signals depend on $\mu$ through both their oscillation frequency and the factor $e^{-\pi\mu}$ \cite{am,lbp,Bhattacharya:2026spa}, using the static curvature in place of the pole would shift $\mu$ by $\simeq4\times10^{-3}$. The Boltzmann factor will also shift by $\simeq1\%$ at this benchmark value; the shift grows with $g_b$. A point to note that these
values only describe the canonical scalar on the specified external geometry. A scalaron prediction would additionally require matching on the
gravitational vacuum and including metric fluctuations at the same order which we leave for future studies.

The next perturbative correction requires the renormalized nonlocal
two-loop kernel on the resonance sheet. Appendix~\ref{app:two}
collects its mean-field, vertex and counter-term contributions.
We also compare with the finite-cutoff FRG tests in Appendix~\ref{app:frg}, and perform the check with the
order-by-order construction. The continuum two-loop pole and width
remain to be evaluated.

\section*{Data availability}
The numerical scan, benchmark data, and Python programs used to evaluate
the spectral integrals and generate the figure will provided as ancillary files with the arXiv after the publication. Till then it can be obtained from the authors upon reasonable request. 

\section*{Use of AI tools}
Standard AI tools such as OpenAI ChatGPT/Codex and Anthropic Claude were used to assist with mathematical derivations, independent symbolic and numerical cross-checks, code implementation, literature identification, and editing of the manuscript. All derivations, numerical results, and references were checked by the authors, who take full responsibility for the content of this article.

\appendix
\section{Finite conversion and numerical evaluation}\label{app:conversion}
\subsection{Reference-subtraction benchmarks}\label{app:reference}
Let us compare with the subtraction-based calculation.
$u=\sqrt s$ in \eqref{eq:c} gives
\begin{align}
c&\simeq-0.121, & b_0&\simeq7.98\times10^{-4},\\
v_1/v_0&\simeq0.0215, & \Delta_0&\simeq0.588.
\end{align}
Replacing only the loop integrals by their flat-space counterparts,
keeping the same scalar inputs, gives us $\Delta_{0,\rm flat}
\simeq0.625$. The difference $-0.037$ is not a comparison
of two self-consistent gravitational vacua though.

At fixed numerical values of $q,j,\lambda$, scales
$\bar\mu/M_0=1/2,1,2$ yield curvature squared-mass shifts of
$6.7\%,3.5\%,0.24\%$, respectively.
These are not an error band for a single matched prediction.
One-loop running in the convention as described in \eqref{eq:action} gives
\begin{equation}
 \beta_\lambda=\hbar\frac{18\lambda^2}{16\pi^2},\qquad
 \beta_q=\hbar\frac{6\lambda(q-\mathcal{R}/6)}{16\pi^2},\qquad
 \beta_j=O(\hbar^2).
\end{equation}
For any coupling $g$, $\beta_g=\mathrm dg/\mathrm d\log\bar\mu$
denotes its renormalization-group beta function equations (RGE); it is distinct from
the finite polynomial coefficient $\beta$ in Sec.~\ref{sec:ren}.
The symbol $\Delta_{0,\rm flat}$ depicts the curvature-mass shift with
only the loop integrals replaced by their flat-space values.
Running the inputs and the minimum consistently then cancels the
explicit scale dependence through the calculated order.

\subsection{Finite conversion}

For any reference theory let $U=V+\hbar U_1$, with derivatives
at fixed $H$ and $\bar\mu$, and $C_m=\partial C/\partial m^2$:
\begin{align}
 U_1'&=3\lambda v C,\\
 U_1''&=3\lambda C+18\lambda^2v^2C_m,\\
 U_1''''&=54\lambda^2C_m+648\lambda^3v^2C_{mm}
                         +648\lambda^4v^4C_{mmm}.
\end{align}
In these mass derivatives, $m^2$ denotes the full fluctuation mass
argument of $C$, estimated at $M_0^2$, not the curvature-independent
parameter in the action. Thus $C_{mm}$ and $C_{mmm}$ are its second
and third derivatives with respect to that mass squared. The primes on
$U_1$ differentiate the background field; $U_1$ is the one-loop
potential coefficient.
For $\phi_R=\sqrt N\,\phi$, the expansion gives
\begin{align}
 v_R&=v_0+\hbar(v_1+n_1v_0/2),\\
 \lambda_R^{(0)}&\equiv U_R''''(v_R)/6
 =\lambda+\hbar[U_1''''(v_0)/6-2n_1\lambda].
 \label{eq:lambdaresp}
\end{align}
The superscript $(0)$ denotes the zero external harmonic configuration,
not tree order. 
For the curvature derivative the normalization $N$ is fixed once,
at $\mathcal{R}_*$. It is not differentiated along the family.
Here $C_R$ denotes the partial curvature derivative of $C$ at fixed
field, couplings and dimensional subtraction scale, and $C_{mR}$
denotes its mixed mass-squared and curvature derivative. These derivative
subscripts should be disentangled from the response-normalization
subscript on $U_R$.
With $c_s=\partial_sc$, $c_{ss}=\partial_s^2c$ at fixed $u$,
\begin{align}
 C_R&=\frac{c}{12}+c_s\left(\xi-\frac{s}{12}\right)
                       +\frac{s-2}{192\pi^2},\\
 C_{mR}&=\frac1{H^2}\left[
 c_{ss}\left(\xi-\frac{s}{12}\right)+\frac1{192\pi^2}\right],\\
 \varkappa_*&=\xi+\hbar[3\lambda C_R
                  +18\lambda^2v_0^2C_{mR}-n_1\xi].
\end{align}
These are fixed-dimensional-scale derivatives, with the expressions known
$\partial_{\mathcal{R}}(M_0^2/H^2)=(\xi-s/12)/H^2$.
They agree with independent finite differences in $\mathcal{R}$ in the supplied
script. 

\subsection{Numerical evaluation}
The principal value in the dispersive part requires quite some care at the pole.
For $x>9/4$, set $\kappa_x=\sqrt{x-9/4}$.
Using $\operatorname{PV}\int_0^\infty\dd\kappa/(\kappa^2-\kappa_x^2)=0$
and $\int_0^\infty\dd\kappa/(\kappa^2+9/4)=\pi/3$ gives
\begin{equation}
 \operatorname{Re}\B(-x-i0)-b_0
 =\int_0^\infty\dd\kappa\,[\rho_2(\kappa)-\rho_2(\kappa_x)]
       \frac{x}{(\kappa^2-\kappa_x^2)(\kappa^2+9/4)}
       -\frac{\pi\rho_2(\kappa_x)}{3}.
 \label{eq:pv}
\end{equation}
The suppressed internal-mass argument in $\rho_2(\kappa)$ remains
fixed.
The removable singularity is handled before quadrature.
The tail is mapped to a finite interval by $\zeta=1/\kappa$.
We compare Gaussian quadrature orders 64, 96 and 144, and then
differentiate the external variable at fixed internal inputs.
An independent harmonic projection then gives
\begin{equation}
 \B(4)-\B(0)=\frac{3}{8\pi^2}\sum_{n=0}^\infty
 \left[
 \frac{(n+1)(n+2)(n+3)}{3(e_n+s)(e_{n+1}+s)}
 -\frac{\mathcal N_n}{(e_n+s)^2}\right],\quad e_n=n(n+3).
\end{equation}
The summation index $n$ labels internal harmonics, $e_n$ is their
Laplacian eigenvalue in units of $H^2$, and
$\mathcal N_n=(n+1)(n+2)(2n+3)/6$ is the degeneracy.
The harmonic projection and spectral quadrature differ approximately by $6.4\times10^{-13}$
at the numerical benchmark. This checks normalization, not omitted loop orders.
We also checked the cancellation of arbitrary local
polynomials \eqref{eq:poly}, agreement of the two pole parametrizations,
and derivative stability in \eqref{eq:lambdaresp}.


\subsection{Derivation of the leading curvature terms}\label{app:curvature}

Let us put $m=M_0$, $p^2=H^2w$, and $y=p^2/m^2$, holding the full
mass $m$ (including its curvature coupling) fixed in the expansion.
After that, let us write the flat bubble, up to a local constant, as
\begin{equation}
 16\pi^2 B_{\rm flat}(p^2)=-\log(m^2/\bar\mu^2)+f(y),\qquad
 f(y)=-\int_0^1\dd\theta\,\log[1+\theta(1-\theta)y].
\end{equation}
Here $B$ is the dimensionless bubble as a function of dimensional $p^2$;
$\mathcal B(w)=B(H^2w)$. Let $r$ be geodesic distance and
$P_0(r)=2J_1(pr)/(pr)$ the normalized flat radial harmonic.
Here, $p$ is the radial Euclidean momentum magnitude, $J_1$ the Bessel
function of the first kind of order one, $G_H$ the curved-space free
propagator and $G_0$ its flat-space limit in this subsection. The symbols
$P_H$ and $P_0$ denote normalized curved and flat radial harmonics;
the distance $r$ is unrelated to the benchmark ratio $M/H$.
When we look in the first order in curvature, the propagator and harmonic can be expressed as
\begin{align}
 G_H(r)&=G_0(r)+H^2\left[\frac{r^2}{4}G_0(r)
                       -2\partial_{m^2}G_0(r)\right]+O(H^4),\\
 P_H(r)&=P_0(r)+H^2\left[\frac{r^2}{4}P_0(r)
                       +2\partial_{p^2}P_0(r)\right]+O(H^4).
\end{align}
The first line follows from the Van Vleck factor
$1+H^2r^2/4$ and the scalar heat-kernel coefficient $\mathcal{R}/6=2H^2$,
with the full mass extracted from the heat kernel.
The second expression follows by expanding
$P_H''+3H\cot(Hr)P_H'+p^2P_H=0$, with $P_H(0)=1$.
The radial measure is $r^3(1-H^2r^2/2)\dd r$, so its correction
cancels the two propagator Van Vleck factors.
Using the radial Fourier identity
$\nabla_p^2B=8\partial_{p^2}B+4p^2\partial_{p^2}^2B$ gives
\begin{equation}
 B_H=B_{\rm flat}
 +H^2\left[-2\partial_{m^2}B_{\rm flat}
          -p^2\partial_{p^2}^2B_{\rm flat}\right]+O(H^4).
\end{equation}
The operator $\nabla_p^2$ is the four-dimensional momentum-space
Laplacian. The symbols $B_H$ and $B_R$ denote the curved bubble and its
response subtraction expressed in terms of dimensional momentum.
The mass derivative here is at fixed $p^2$. Consequently,
\begin{equation}
 16\pi^2B_H=-\log(m^2/\bar\mu^2)+f(y)+\frac{H^2}{m^2}h(y)
 +O(H^4/m^4),\quad h(y)=2+2yf'(y)-yf''(y),
\end{equation}
up to local subtraction terms that cancel in the response.
The finite harmonic chord is at $p^2=4H^2$, which is not an infinitesimal
derivative. Applying its subtraction will give us
\begin{align}
 16\pi^2B_R&=f(y)-yf'(0)+\frac{H^2}{m^2}k(y)+O(H^4/m^4),\\
 k(y)&=h(y)-h(0)-yh'(0)-2yf''(0).
\end{align}
The functions $f$, $h$ and $k$ encode the flat bubble, its leading
curvature correction, and the corresponding subtracted correction.
Primes on these functions differentiate $y$, unlike the radial primes
on $P_H$ as was above.
Since $s=m^2/H^2=\mu^2+9/4$, evaluation at $y=-1$ gives
\begin{align}
 d_1=k(-1)&=-2f'(-1)+f''(-1)-\frac3{10},\\
 q_1=-k'(-1)&=-2f'(-1)+3f''(-1)-f'''(-1)-\frac3{10}.
\end{align}
The elementary integrals that we need, with $\vartheta=\theta(1-\theta)$, are
\begin{align}
 f'(-1)&=-\int_0^1\frac{\vartheta\,\dd\theta}{1-\vartheta}
          =1-\frac{2\pi}{3\sqrt3},\\
 f''(-1)&=\int_0^1\frac{\vartheta^2\,\dd\theta}{(1-\vartheta)^2}
          =\frac53-\frac{8\pi}{9\sqrt3},\\
 f'''(-1)&=-2\int_0^1\frac{\vartheta^3\,\dd\theta}{(1-\vartheta)^3}
          =4-\frac{20\pi}{9\sqrt3}.
\end{align}
Together with $f'(0)=-1/6$ and $f''(0)=1/30$, these give us
Eqs.~\eqref{eq:Dcurvature} and \eqref{eq:Qcurvature}.

\section{Perturbative FRG identity and implementation checks}\label{app:frg}
In this section we compare the DS and FRG calculations coefficient by coefficient
when they use the same action, counterterms and boundary conditions.
For a field-independent regulator $R_k$, the effective average action
obeys the well-knwon Wetterich equation \cite{wetterich}
\begin{equation}
 \partial_\tau\Gamma_k=\frac{\hbar}{2}
 \Tr[(\Gamma_k^{(2)}+R_k)^{-1}\partial_\tau R_k],
 \qquad \tau=\log(k/k_{\rm ref}).
\end{equation}
The scale $k$ is an infrared regulator scale, $k_{\rm ref}$ a fixed
reference scale, and $\Gamma_k$ the effective average action.
A dot denotes differentiation with respect to the flow variable $\tau$,
not cosmic time. The coefficients $\Gamma_{1,k}$ and $\Gamma_{2,k}$
are the one- and two-loop terms in its strict expansion; $S^{(2)}$ is
the Hessian of the classical action.
With $G_k=(S^{(2)}+R_k)^{-1}$, its expansion then gives
\begin{align}
 \partial_\tau\Gamma_{1,k}&=\frac12\Tr(G_k\dot R_k),\\
 \partial_\tau\Gamma_{2,k}&=-\frac12
 \Tr(G_k\Gamma_{1,k}^{(2)}G_k\dot R_k).
 \label{eq:frgtwo}
\end{align}
At one loop order,
\begin{equation}
 \Gamma_{1,0}=\Gamma_{1,k_m}
 +\frac12\Tr\log K-\frac12\Tr\log(K+R_{k_m}).
\end{equation}
The matching scale $k_m$ is the finite upper boundary of the integrated
flow. In the regulator examples below, $k$ is measured in units of $H$
while $R_{k,n}$ in given in units of $H^2$, so that $e_n=n(n+3)$ remains dimensionless.
The finite-$k_m$ boundary functional must contain the matching
determinant and counterterms. Setting it to zero arbitrarily
changes the theory. The perturbative content and distinction
from nonexact one-loop-looking flows are very well discussed by Litim
and Pawlowski in Ref. \cite{litimtwo}.

With identical finite harmonic sums, two regulator shapes
$R_{k,n}=k^2$ and $R_{k,n}=k^2e^{-e_n/k^2}$ reproduce the
one-loop determinant to residual values below $10^{-12}$.
For the two-loop functional below, direct evaluation and integrated
FRG differ by less than $1.5\times10^{-14}$ in finite-cutoff tests.
These are implementation checks of an identity, and should be treated as comparisons of
independent observables or estimates of missing continuum contributions.
Keeping the full $\Gamma_{1,k}^{(2)}$ in \eqref{eq:frgtwo}
is crucial here: replacing it by a local running mass drops the
bubble dependence. A nonperturbative FRG truncation would be
a different comparison which is not the case here.

\section{Formal two-loop construction}\label{app:two}
\subsection{Functional, subtractions, and background shift}

At two loops the pole receives contributions both from shifting the
background and from the external-harmonic dependence of the two-point
kernel. Let us first determine the shift from the effective action and
then differentiate the action with respect to a general background to
retain the information needed at the pole.
We write $S_B$ for the regulated bare action and $S_1,S_2$ for its
one- and two-loop counterterm functionals. For a general background,
$G=K[\varphi]^{-1}$ and $C_x=G(x,x)$; $\int_{xy}$ depicts two
covariant spacetime integrations.
For $S_B=S_E+\hbar S_1+\hbar^2S_2+\cdots$, the full regulated
two-loop coefficient yields
\begin{equation}
 \Gamma_2[\varphi]=\frac{3\lambda}{4}\int_xC_x^2
 -3\lambda^2\int_{xy}\varphi_x\varphi_yG_{xy}^3
 +\frac12\Tr(GS_1^{(2)})+S_2 .
 \label{eq:gamma2}
\end{equation}
The quartic vertex has three Wick pairings; the pair of cubic
vertices has $3!=6$ fully connecting contractions.
The nine contractions with only one connecting line are
one-particle reducible. These are removed by the Legendre transform.
The insertion term cancels one-loop sub-divergences and cannot
be replaced by squaring a finite coincident propagator.
For example, if $C_\epsilon=c_{-1}/\epsilon+c_0+\epsilon c_1+\cdots$,
the finite part of $C_\epsilon^2$ includes $2c_{-1}c_1$.

The coefficients $c_{-1},c_0,c_1$ in this Laurent expansion are the
pole, finite and first positive-order regulator coefficients, respectively;
they are not the dimensionless function $c(s,u)$.
The superscript $\mathrm{ct}$ below labels counterterms.
Counterterms include $\delta Z_2(\nabla\varphi)^2/2$,
$\delta m_2^2\varphi^2/2$, $\delta\xi_2\mathcal{R}\varphi^2/2$,
$\delta\lambda_2\varphi^4/4$, and $-\delta j_2\varphi$,
as well as field-independent geometric terms.
A continuum calculation needs a consistent regulator,
subdivergence subtraction and extension of the same response
conditions to order two. We do not estimate any continuum
calculation numerically here.

For a uniform $v$, let us define $m^2=q+3\lambda v^2$,
$C=C(m^2)$ and $\mathcal T(m^2)=\int_yG(x,y)^3$.
The diagrammatic potential and derivatives are
\begin{align}
 U_{2,\rm diag}&=\frac{3\lambda}{4}C^2-3\lambda^2v^2\mathcal T,\\
 U_{2,\rm diag}'&=9\lambda^2vCC_m-6\lambda^2v\mathcal T
                                     -18\lambda^3v^3\mathcal T_m,\\
 U_{2,\rm diag}''&=9\lambda^2CC_m
       +54\lambda^3v^2(C_m^2+CC_{mm})-6\lambda^2\mathcal T
       -90\lambda^3v^2\mathcal T_m-108\lambda^4v^4\mathcal T_{mm}.
\end{align}
The subscript $\mathrm{diag}$ retains the two explicit vacuum diagrams,
without the counterterm insertions. The derivatives $\mathcal T_m,\mathcal T_{mm}$ act
on the full internal mass squared, and $U_2$ is the complete two-loop
potential coefficient including counter-terms. The curvature
formula with the loop-potential derivatives are evaluated at $v_0$.
Counterterms in \eqref{eq:gamma2} must also be differentiated.
The minimum and curvature then satisfies
\begin{align}
 v_2&=-\frac{3\lambda v_0v_1^2+v_1U_1''(v_0)+U_2'(v_0)}{M_0^2},
 \label{eq:v2}\\
 M_{\rm curv}^2
 &=M_0^2+\hbar[6\lambda v_0v_1+U_1'']
 +\hbar^2[6\lambda v_0v_2+3\lambda v_1^2
                +v_1U_1'''+U_2''] .
\end{align}
Here DS1 means the one-point Dyson--Schwinger equation
\eqref{eq:ds1}. Its coincidence coefficients are $C_0=G_0(x,x)$ and
$C_1=G_1(x,x)$; $T_0(x,x,x)$ is the leading connected three-point
coefficient evaluated at coincidence.
DS1 independently leads to
$M_0^2v_2+3\lambda v_0v_1^2+
3\lambda(v_0C_1+v_1C_0)+\lambda T_0(x,x,x)=0$.
Using $C_1=(6\lambda v_0v_1+3\lambda C_0)C_m
-6\lambda^2v_0^2\mathcal T_m$ reproduces \eqref{eq:v2}.

\subsection{Full nonlocal Hessian}
The two-point kernel is
\begin{align}
 \Gamma^{(2)}[v]&=K_0+\hbar\HH_1+\hbar^2\HH_2+\cdots,\\
 \HH_2&=(6\lambda v_0v_2+3\lambda v_1^2)\id
       +v_1\partial_v\Gamma_1^{(2)}[v_0]
       +\Gamma_2^{(2)}[v_0].
\end{align}
The kernel $\mathcal H_2$ is the two-loop inverse-propagator
coefficient, and $\id$ is the identity operator with covariant delta
kernel.
To obtain $\Gamma_2^{(2)}[v_0]$, we take two functional derivatives
of $\Gamma_2[\varphi]$ before setting $\varphi=v_0$.
For arbitrary variations $f,g$, let us define
\begin{align}
 A_f&=6\lambda\varphi f,\quad A_g=6\lambda\varphi g,
 \quad A_{fg}=6\lambda fg,\\
 G_f&=-GA_fG,\quad
 G_{fg}=GA_gGA_fG+GA_fGA_gG-GA_{fg}G,\\
 C_f&=(G_f)_{xx},\quad C_{fg}=(G_{fg})_{xx},\quad
 \Pi_{xy}=\varphi_x\varphi_y,\\
 \Pi_f&=f_x\varphi_y+\varphi_xf_y,\quad
 \Pi_{fg}=f_xg_y+g_xf_y .
\end{align}
The operators $A_f,A_g,A_{fg}$ are variations of $K$, acting by
multiplication. A subscript $f$ denotes the directional variation
$\delta_f=\int_x f_x\delta/\delta\varphi_x$, and $fg$ denotes two
successive variations. Therefore, $G_f,G_{fg}$ vary the propagator,
$C_f,C_{fg}$ its coincidence, and $\Pi_f,\Pi_{fg}$ the endpoint product
$\Pi_{xy}$. The test functions $f,g$ here are unrelated to $f(y)$ are shown in
Appendix~\ref{app:curvature}.
Then
\begin{align}
 \delta_f\delta_g\Gamma_{2,\rm diag}
 &=\frac{3\lambda}{2}\int_x(C_fC_g+CC_{fg})\nonumber\\
 &\quad-3\lambda^2\int_{xy}
 \left[\Pi_{fg}G^3+3\Pi_fG^2G_g+3\Pi_gG^2G_f
          +\Pi(6GG_fG_g+3G^2G_{fg})\right].
 \label{eq:hessian2}
\end{align}
Products under $\int_{xy}$ are point-wise.
Writing $C^{\ct}=S_1^{(2)}$, the remaining terms are given by
\begin{equation}
 \frac12\Tr(G_{fg}C^{\ct}
 +G_fC_g^{\ct}+G_gC_f^{\ct}+GC_{fg}^{\ct})+S_{2,fg}.
\end{equation}
The symbol $C^{\ct}$ is a counterterm Hessian, not a coincident
propagator; its $f,g$ subscripts and $S_{2,fg}$ denote the same directional
variations.
Only at $v_0=0$ does the familiar $-6\lambda^2G^3$ sunset
exhaust this source of nonlocal structure and the terms.
A second KL convolution for $G^3$ alone is insufficient on
the nonzero-mean branch.
For an exponential scalaron potential (Starobinsky-like), fifth and sixth derivatives
also enter when the two-loop diagrams are differentiated;
substituting only $g_3,g_4$ into a quartic Hessian would be simply insufficient.

\subsection{Pole and residue at order two}
For any consistently normalized kernel when we write
$F=w+s+\hbar \Sigma_1(w)+\hbar^2\Sigma_2(w)$ and
$x_*=s+\hbar p_1+\hbar^2p_2$, they are on the same resonance sheet.
The functions $\Sigma_1,\Sigma_2$ are the one- and two-loop inverse-kernel
coefficients, with $\Sigma_1$ as in Sec.~\ref{sec:ren}, and $p_1,p_2$ the corresponding pole shifts. Primes here as usual
differentiate the external variable $w$ at fixed internal inputs.
Taylor expansion yields
\begin{align}
 p_1&=\Sigma_1(-s),\qquad p_2=\Sigma_2(-s)-p_1\Sigma_1'(-s),\\
 Z_*&=1-\hbar \Sigma_1'(-s)
 +\hbar^2\{[\Sigma_1'(-s)]^2+p_1\Sigma_1''(-s)-\Sigma_2'(-s)\},\\
 \sqrt{x_*}&=\sqrt s+\hbar\frac{p_1}{2\sqrt s}
 +\hbar^2\left(\frac{p_2}{2\sqrt s}
                       -\frac{p_1^2}{8s^{3/2}}\right).
\end{align}


\begin{thebibliography}{99}
\bibitem{chenwang} { X. Chen and Y. Wang,
Large non-Gaussianities with intermediate shapes from quasi-single field inflation,
Phys. Rev. D \textbf{81}, 063511 (2010),
\href{https://arxiv.org/abs/0909.0496}{arXiv:0909.0496}.}
\bibitem{am} { N. Arkani-Hamed and J. Maldacena,
Cosmological collider physics,
\href{https://arxiv.org/abs/1503.08043}{arXiv:1503.08043}.}
\bibitem{lbp} { H. Lee, D. Baumann, and G. L. Pimentel,
Non-Gaussianity as a particle detector,
JHEP \textbf{12} (2016) 040,
\href{https://arxiv.org/abs/1607.03735}{arXiv:1607.03735}.}
\bibitem{Bhattacharya:2026spa}
S.~Bhattacharya, M.~Fasiello, A.~Ghoshal and G.~Tasinato,
[arXiv:2610.29885 [astro-ph.CO]].
\bibitem{cwx17} { X. Chen, Y. Wang, and Z.-Z. Xianyu,
Standard Model mass spectrum in inflationary universe,
JHEP \textbf{04} (2017) 058,
\href{https://arxiv.org/abs/1612.08122}{arXiv:1612.08122}.}
\bibitem{bros} J. Bros, H. Epstein, and U. Moschella,
Particle decays and stability on the de Sitter universe,
Ann. Henri Poincar\'e \textbf{11}, 611 (2010),
\href{https://arxiv.org/abs/0812.3513}{arXiv:0812.3513}.
\bibitem{bem08} { J. Bros, H. Epstein, and U. Moschella,
Lifetime of a massive particle in a de Sitter universe,
JCAP \textbf{02} (2008) 003,
\href{https://arxiv.org/abs/hep-th/0612184}{arXiv:hep-th/0612184}.}
\bibitem{boyanovsky} D. Boyanovsky and H. J. de Vega,
Particle decay in inflationary cosmology,
Phys. Rev. D \textbf{70}, 063508 (2004),
\href{https://arxiv.org/abs/astro-ph/0406287}{arXiv:astro-ph/0406287}.
\bibitem{jlr} D. P. Jatkar, L. Leblond, and A. Rajaraman,
On the Decay of Massive Fields in de Sitter,
Phys. Rev. D \textbf{85}, 024047 (2012),
\href{https://arxiv.org/abs/1107.3513}{arXiv:1107.3513}.
\bibitem{marolf} D. Marolf and I. A. Morrison,
The IR stability of de Sitter QFT: results at all orders,
Phys. Rev. D \textbf{84}, 044040 (2011),
\href{https://arxiv.org/abs/1010.5327}{arXiv:1010.5327}.
\bibitem{mm10} { D. Marolf and I. A. Morrison,
The IR stability of de Sitter: Loop corrections to scalar propagators,
Phys. Rev. D \textbf{82}, 105032 (2010),
\href{https://arxiv.org/abs/1006.0035}{arXiv:1006.0035}.}
\bibitem{mms} { D. Marolf, I. A. Morrison, and M. Srednicki,
Perturbative S-matrix for massive scalar fields in global de Sitter space,
Class. Quant. Grav. \textbf{30}, 155023 (2013),
\href{https://arxiv.org/abs/1209.6039}{arXiv:1209.6039}.}
\bibitem{dpgk} L. Di Pietro, V. Gorbenko, and S. Komatsu,
Analyticity and Unitarity for Cosmological Correlators,
JHEP \textbf{03} (2022) 023,
\href{https://arxiv.org/abs/2108.01695}{arXiv:2108.01695}.
\bibitem{hpsv} M. Hogervorst, J. Penedones, and K. Salehi Vaziri,
Towards the non-perturbative cosmological bootstrap,
JHEP \textbf{02} (2023) 162,
\href{https://arxiv.org/abs/2107.13871}{arXiv:2107.13871}.
\bibitem{kl} M. Loparco, J. Penedones, K. Salehi Vaziri, and Z. Sun,
The K\"all\'en-Lehmann representation in de Sitter spacetime,
JHEP \textbf{12} (2023) 159,
\href{https://arxiv.org/abs/2306.00090}{arXiv:2306.00090}.
\bibitem{ablp} { N. Arkani-Hamed, D. Baumann, H. Lee, and G. L. Pimentel,
The cosmological bootstrap: inflationary correlators from the notion of symmetries,
JHEP \textbf{04} (2020) 105,
\href{https://arxiv.org/abs/1811.00024}{arXiv:1811.00024}.}
\bibitem{xz} { Z.-Z. Xianyu and H. Zhang,
Bootstrapping one-loop inflation correlators with the spectral decomposition,
JHEP \textbf{04} (2023) 103,
\href{https://arxiv.org/abs/2211.03810}{arXiv:2211.03810}.}
\bibitem{zhang}
H.~Zhang, Dimensional Regularization of Bubble Diagrams in de Sitter
Spacetime, JHEP \textbf{02} (2026) 119,
\href{https://arxiv.org/abs/2507.19318}{arXiv:2507.19318}.
\bibitem{premkumar} { A. Premkumar,
Regulating loops in de Sitter spacetime,
Phys. Rev. D \textbf{109}, 045003 (2024),
\href{https://arxiv.org/abs/2110.12504}{arXiv:2110.12504}.}
\bibitem{sy} A. A. Starobinsky and J. Yokoyama,
Equilibrium state of a self-interacting scalar field in the de Sitter background,
Phys. Rev. D \textbf{50}, 6357 (1994),
\href{https://arxiv.org/abs/astro-ph/9407016}{arXiv:astro-ph/9407016}.
\bibitem{bm} M. Beneke and P. Moch,
On dynamical mass generation in Euclidean de Sitter space,
Phys. Rev. D \textbf{87}, 064018 (2013),
\href{https://arxiv.org/abs/1212.3058}{arXiv:1212.3058}.
\bibitem{lopez} D. L\'opez Nacir, F. D. Mazzitelli, and L. G. Trombetta,
To the sphere and back again: de Sitter infrared correlators at NTLO in $1/N$,
JHEP \textbf{08} (2019) 052,
\href{https://arxiv.org/abs/1905.03665}{arXiv:1905.03665}.
\bibitem{gautier} F. Gautier and J. Serreau,
Infrared dynamics in de Sitter space from Schwinger-Dyson equations,
Phys. Lett. B \textbf{727}, 541 (2013),
\href{https://arxiv.org/abs/1305.5705}{arXiv:1305.5705}.
\bibitem{gorbenko} V. Gorbenko and L. Senatore,
$\lambda\phi^4$ in dS,
\href{https://arxiv.org/abs/1911.00022}{arXiv:1911.00022}.
\bibitem{gs} M. Guilleux and J. Serreau,
Quantum scalar fields in de Sitter space from the nonperturbative renormalization group,
Phys. Rev. D \textbf{92}, 084010 (2015),
\href{https://arxiv.org/abs/1506.06183}{arXiv:1506.06183}.
\bibitem{gsp} M. Guilleux and J. Serreau,
Nonperturbative renormalization group for scalar fields in de Sitter space:
beyond the local potential approximation,
Phys. Rev. D \textbf{95}, 045003 (2017),
\href{https://arxiv.org/abs/1611.08106}{arXiv:1611.08106}.
\bibitem{serreau} { J. Serreau,
Effective potential for quantum scalar fields on a de Sitter geometry,
Phys. Rev. Lett. \textbf{107}, 191103 (2011),
\href{https://arxiv.org/abs/1105.4539}{arXiv:1105.4539}.}
\bibitem{weinberg05} { S. Weinberg,
Quantum contributions to cosmological correlations,
Phys. Rev. D \textbf{72}, 043514 (2005),
\href{https://arxiv.org/abs/hep-th/0506236}{arXiv:hep-th/0506236}.}
\bibitem{sz10} { L. Senatore and M. Zaldarriaga,
On loops in inflation,
JHEP \textbf{12} (2010) 008,
\href{https://arxiv.org/abs/0912.2734}{arXiv:0912.2734}.}
\bibitem{cwx16} { X. Chen, Y. Wang, and Z.-Z. Xianyu,
Loop corrections to Standard Model fields in inflation,
JHEP \textbf{08} (2016) 051,
\href{https://arxiv.org/abs/1604.07841}{arXiv:1604.07841}.}
\bibitem{cfg} S. Choudhury, M. Frasca, and A. Ghoshal,
Mass gap in non-perturbative quadratic $\mathcal R^2$ gravity via Dyson-Schwinger,
Nucl. Phys. B \textbf{1022}, 117269 (2026),
\href{https://arxiv.org/abs/2501.16445}{arXiv:2501.16445}.
\bibitem{bms} { C. M. Bender, K. A. Milton, and V. M. Savage,
Solution of Schwinger-Dyson equations for $\mathcal{PT}$-symmetric quantum field theory,
Phys. Rev. D \textbf{62}, 085001 (2000),
\href{https://arxiv.org/abs/hep-th/9907045}{arXiv:hep-th/9907045}.}
\bibitem{fg21cqg} { M. Frasca and A. Ghoshal,
Mass gap in strongly coupled infinite derivative non-local Higgs: Dyson-Schwinger approach,
Class. Quant. Grav. \textbf{38}, 175013 (2021),
\href{https://arxiv.org/abs/2011.10586}{arXiv:2011.10586}.}
\bibitem{fg21jhep} { M. Frasca and A. Ghoshal,
Diluted mass gap in strongly coupled non-local Yang-Mills,
JHEP \textbf{07} (2021) 226,
\href{https://arxiv.org/abs/2102.10665}{arXiv:2102.10665}.}
\bibitem{fg24} { M. Frasca and A. Ghoshal,
Yukawa theory in non-perturbative regimes: towards confinement, exact $\beta$-function and conformal phase,
Eur. Phys. J. C \textbf{84}, 1101 (2024),
\href{https://arxiv.org/abs/2306.17818}{arXiv:2306.17818}.}
\bibitem{fgo25} { M. Frasca, A. Ghoshal, and N. Okada,
Nonperturbative origin of the electroweak scale: RGE in strongly-coupled dark gauge theories via the Dyson-Schwinger approach,
Phys. Rev. D \textbf{111}, 115016 (2025),
\href{https://arxiv.org/abs/2402.12462}{arXiv:2402.12462}.}
\bibitem{fgo24} { M. Frasca, A. Ghoshal, and N. Okada,
Non-perturbative origin of the electroweak scale with Dyson-Schwinger: fermionic mass gap and higher-order excitations,
\href{https://arxiv.org/abs/2410.00135}{arXiv:2410.00135}.}
\bibitem{fg26} { M. Frasca and A. Ghoshal,
Review of strongly coupled regimes in gravity with Dyson-Schwinger approach,
\href{https://arxiv.org/abs/2603.23687}{arXiv:2603.23687}.}
\bibitem{starobinsky} { A. A. Starobinsky,
A new type of isotropic cosmological models without singularity,
Phys. Lett. B \textbf{91}, 99 (1980).}
\bibitem{sf} { T. P. Sotiriou and V. Faraoni,
$f(R)$ theories of gravity,
Rev. Mod. Phys. \textbf{82}, 451 (2010),
\href{https://arxiv.org/abs/0805.1726}{arXiv:0805.1726}.}
\bibitem{ruf} M. S. Ruf and C. F. Steinwachs,
Quantum equivalence of $f(R)$ gravity and scalar-tensor theories,
Phys. Rev. D \textbf{97}, 044050 (2018),
\href{https://arxiv.org/abs/1711.07486}{arXiv:1711.07486}.
\bibitem{wetterich} C. Wetterich,
Exact evolution equation for the effective potential,
Phys. Lett. B \textbf{301}, 90 (1993),
\href{https://arxiv.org/abs/1710.05815}{arXiv:1710.05815}.
\bibitem{litimtwo} D. F. Litim and J. M. Pawlowski,
Perturbation theory and renormalisation group equations,
Phys. Rev. D \textbf{65}, 081701 (2002),
\href{https://arxiv.org/abs/hep-th/0111191}{arXiv:hep-th/0111191}.

\end{thebibliography}
\end{document}